# Large electrostrain ~ 1% in thin polycrystalline $BaTiO_3$ piezoceramic without defect dipoles

Getaw Abebe Tina[1], Gobinda Das Adhikary[1,2] and Rajeev Ranjan[1]*

*[1]Department of Materials Engineering, Indian Institute of Science, Bangalore-560012, India.*

*[2]Department of Metallurgical and Materials Engineering, Indian Institute of Technology, Kharagpur, India.*

## Abstract

Ferroelectric materials exhibit electric field driven electric field driven phase change and/or reorientation of the ferroelectric-ferroelastic domains. The strain developed in this process makes them useful in the design of compact and energy efficient precision actuators. Recently claims have been made that certain types of chemical modifications which create defect dipoles in Pb-free oxide ferroelectrics can enable them exhibit very large electrostrain ~1% or higher. Using the classical Pb-free $BaTiO_3$ as a model example, we demonstrate here that such large electrostrain can be achieved even without defect dipoles. We show that large electrostrain of ~1% or higher is rather enabled when the thickness is reduced to such an extent that a large fraction of the grains becomes less triaxially constrained and increase their domain switching capability. We also show that the often-ignored oxygen vacancies, formed inevitably during high temperature synthesis of such oxides, play a deterministic role in influencing the electrodeformation behaviour in such a thickness regime. While specimens with lesser oxygen vacancies exhibit large symmetric electrostrain in both the positive and negative half cycles, those with higher oxygen vacancies exhibit huge strain asymmetry on field reversal. We establish this asymmetric macrostrain behaviour to the asymmetric switching of the domains at the positive and the negative electrodes. Our results confirm that large electrostrain in Pb-free polycrystalline piezoceramics is primarily caused by the decrease in the intergranular clamping in small thickness regime and is not driven by defect dipoles (created deliberately through chemical modifications or formed unintentionally due to escape of lattice oxygen during the synthesis process). The understanding developed here regarding the control of the electrodeformation behaviour of Pb-free piezoceramics through the control of the thickness and oxygen vacancies can be used for the design and development of miniaturized monolithic multiaxial sensors/actuators.

**Corresponding author: rajeev@iisc.ac.in*

Large electric field driven longitudinal strain ~1% or higher has traditionally been reported in suitably oriented single crystals of ferroelectric perovskite based piezoelectric materials [1-5]. For example, the (100) oriented rhombohedral compositions close to the morphotropic phase boundary of $Pb(Zn_{1/3}Nb_{2/3})O_3$-$PbTiO_3$ crystals exhibits electric-field driven strain ~1.7% at 120 kV/cm [1]. Bulk polycrystalline piezoceramics, on the other hand, comprise of many micron sized grains bonded to each other in random orientations. On the application of electric field, the non-favourably oriented grains mechanically hinder the shape change in the favourably oriented grains during the domain switching process and limit the extent of macroscopic strain the piezoceramic body can develop. The macroscopic electrostrain of a bulk polycrystalline piezoceramics has been expected to be smaller than the maximum strain achievable in its single crystal counterpart [6-9]. Most conventional bulk piezoceramics like PZT or $BaTiO_3$ are reported to exhibit electrostrain ~ 0.3% or less [10].

In contrast to this common perception, in the recent past there have been reports of electrostrain much larger than 0.3% in specifically designed Pb-free compositions of $(K,Na)NbO_3$ (KNN)-based and $(Na,Bi)TiO_3$ (NBT)-based polycrystalline ferroelectric ceramics [11-20]. A common feature observed in most of these reports is the highly asymmetric bipolar strain-field (*S-E*) curves with large strain ~1% or higher in only one-half cycle of the bipolar strain-field (*S-E*) loops; the strain in the other half cycle is rather ordinary and small (< 0.3%). These studies assume that the large electrostrain is driven primarily by defect dipoles deliberately created in the ferroelectric matrix through special types of chemical modifications[11-20].

The idea of tailoring properties of ferroelectric materials by chemical modification is, however, not new. For example, it is well-known that ferroelectrics can be gradually converted to a relaxor ferroelectric by chemically modifying with hetrovalent dopants that create random local electric fields and break the long-range coherence of the spontaneous polarization [21]. The idea that defect dipoles can be used to increase electrostrain in ferroelectrics was reported in 2004 on a single crystal of Fe-doped $BaTiO_3$ [3]. However, for almost two decades after this report, this idea found no further experimental validation in any hetrovalent doped ferroelectric ceramics (expected to comprise of defect dipoles). It is therefore worth examining if the defect dipoles in the Pb-free ferroelectrics like KNN really have a role to play in making them exhibit large strain ~1%, or the large strain is due to some other factor? That thickness may have a significant influence on the electrostrain behaviour of bulk ferroelectric ceramics was not suspected until recently [22-25]. It has been argued that the observation of asymmetric strain on field reversal is likely a manifestation of electrobending and not a longitudinal strain [22-25].

While the debate regarding the phenomenon and mechanism underlying large electrostrain and associated strain asymmetry continues, the development of a systematic understanding requires sustained investigation of the combination of physical (thickness dependence) and chemical (compositional modifications) factors across different ferroelectric material systems. Since most studies reporting large strain in Pb-free piezoceramics also show huge strain asymmetry on field reversal, a perception emerges that both features are interrelated. Whether this is true or not remains an important question to address. Resolving this issue requires model Pb-free ferroelectric systems which, while exhibiting large strain, do not exhibit considerable strain asymmetry on field reversal. An important factor which takes centre stage in this investigation is the often-ignored oxygen vacancies. Oxygen vacancies are inadvertently formed during high-temperature synthesis of all oxide ceramics. While they are generally not considered important in influencing the dielectric and electromechanical behaviour under ordinary circumstances, we show below that they assume crucial role in determining the electrostrain behaviour in the thickness regime when grains become relatively less triaxially constrained and capable of increased switching of the ferroelectric-ferroelastic domains. We demonstrate all these on the classical Pb-free polycrystalline $BaTiO_3$ without subjecting it to any kind of chemical modification, and thereby without deliberately introducing any defect dipoles .

Given the possibility of thin piezoceramic to bend on application of electric field [25-27], it is important to distinguish features of bending from those of longitudinal strain in a conventional electrostrain measurement process. Conventional electrostrain measurement setups comprise of a flat plate bottom electrode on which the piezoceramic rests, gently pressed by a top cylindrical electrode of small diameter (in our case 3 mm), Fig. 1(a-c). In our setup (Radiant Technologies, Inc) the drive (triangular) voltage is applied to the bottom electrode while the top electrode is maintained at 0 V. The strain displayed is the ratio of the displacement of the top electrode with respect to the thickness ($t$) of the piezoceramic. An implicit assumption in this measurement is that the displacement of the top electrode is the change in the thickness ($\Delta t$) of the piezoceramic. This assumption is valid only if the piezoceramic does not bend (Fig. 1(a)). If the piezoceramic bends on application of field such that the top electrode is in contact with the convex surface (Fig. 1(b)), the displacement of the top electrode will be $\Delta t + \delta$. In this situation, the strain displayed by the measuring device will be $(\Delta t + \delta)/t$. While the longitudinal strain of the piezoceramic is $\Delta t/t$, the display will show additional strain of $\delta/t$ due to bending. If the polarity is such that the top electrode is in contact with the concave surface of the bent specimen (Fig. 1(c)) and unbent specimen (Fig. 1(a)), displayed strain can be treated as longitudinal strain $\Delta t/t$ of the piezoceramic.

Polycrystalline BT piezoceramics used in this work are circular discs of 10 mm in diameter and thicknesses varying in the range 0.7 - 0.15 mm. Given that the escape of oxygen from the oxygen sublattice of an oxide material increases with increasing temperature, we derived four different types of BT piezoceramics by densifying at four different temperatures namely 1250 ℃, 1280 ℃, 1300 ℃, and 1350 ℃. All were heated for the same duration (six hours) at their respective temperatures. The piezoceramic specimens are correspondingly labelled as BT1250, BT1280, BT1300 and BT1350. All the specimens exhibit dense microstructures and tetragonal crystal structure (see Supplemental Material in Fig. S1 and S2 [28]). To minimize possible variations between one sample and another, the electrostrain measurements at different thicknesses were performed on the same disc by gradually thinning the disc by removing material from both sides of the surface by grinding. Before the electrostrain measurements, the surface ground discs were thermally annealed to remove the residual stress induced during the surface grinding process.

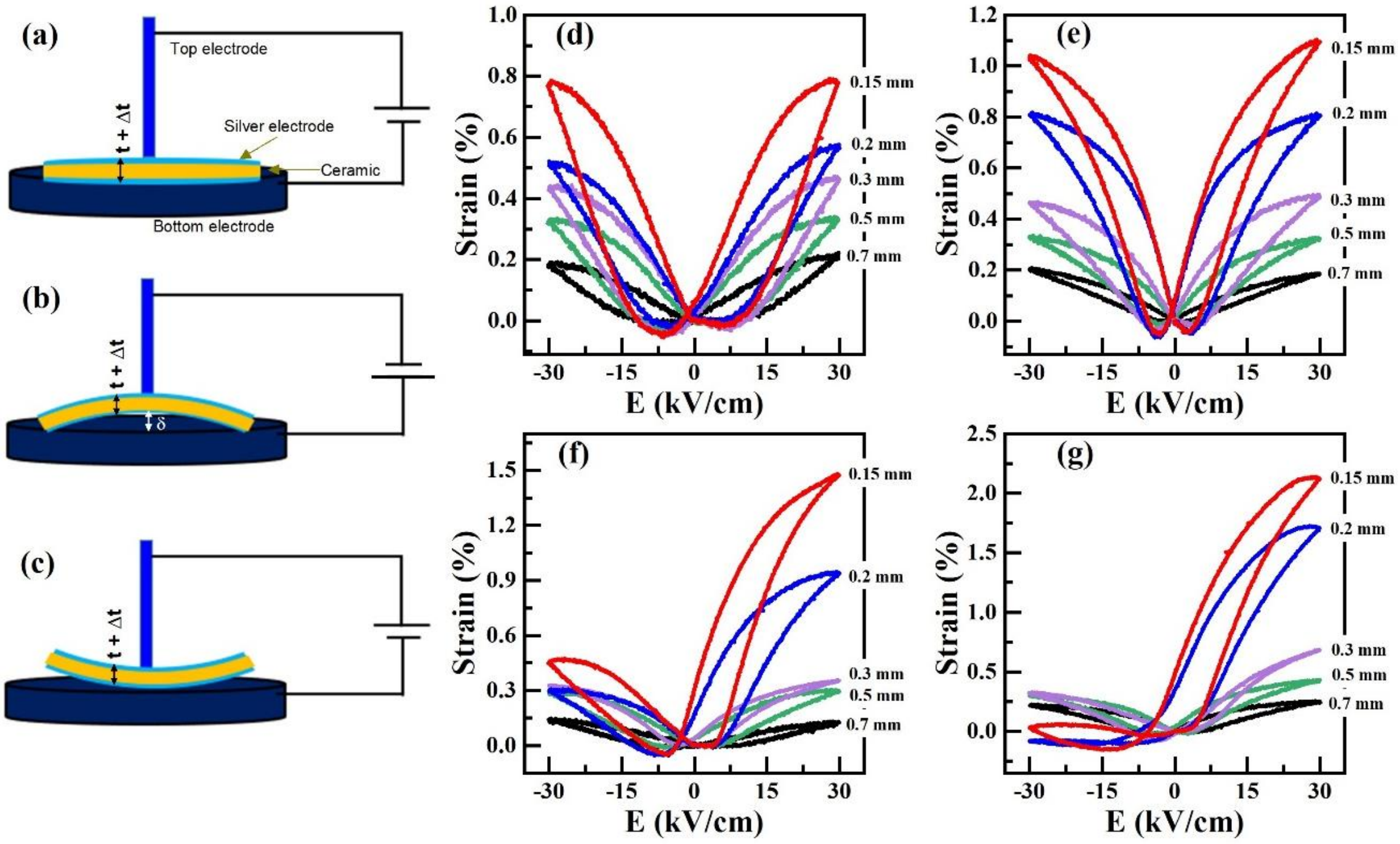

FIG. 1. (a), (b), (c) Schematic of disc bending and its consequence on the displayed strain in conventional electrostrain measurement setups. Bipolar strain-field (*S-E*) curves measured on different thicknesses of $BaTiO_3$ ceramic sintered at (d) 1250 ℃, (e) 1280 ℃, (f) 1300 ℃, and (g) 1350 ℃ under a maximum field of 30 kV/cm at room temperature and frequency of 1Hz.

Fig. 1(d-g) shows bipolar *S-E* loops of BT sintered at different temperatures for various thicknesses in the range 0.7 - 0.15 mm. For BT1250 and BT1280, all bipolar *S-E* loops are nearly symmetrical (strain in the negative and positive half cycles is almost same) down to 0.15 mm thickness (Fig. 1(d) and 1(e)). The electrostrain at 30 kV/cm increases from ~0.2% in specimen with thickness 0.7 mm to ~1.1% in specimen with thickness 0.15 mm, Fig. 1(e). The corresponding high-field converse piezoelectric coefficient $d_{33}$* (= *S/E*) is ~3800 pm/V which is significantly higher than the value reported for thin PZT ($d_{33}$* ~2400 pm/V) [27]. In sharp contrast, the bipolar electrostrain loops of BT1300 and BT1350 the bipolar *S-E* loops are highly asymmetric when the thickness is reduced below 0.3 mm. As per Fig. 1(f) and 1(g), we argue that this asymmetry is manifestation of bending. For a given thickness, the strain asymmetry exhibited by the BT1350 (Fig. 1(g)) is significantly larger in comparison to that shown by BT1300 (Fig. 1(f)). This suggests a larger propensity for bending in BT1350 as compared to that in BT1300.

Since the ferroelectric *P-E* loops remain centered at $E = 0$ (see Supplemental Material [28], Fig. S3(a-d)) even when measured on the thin specimens, the asymmetry in the strain cannot be attributed to development of internal bias field. We also performed bipolar strain-field (*S-E*) measurements on the 0.15 mm discs of BT1250, BT1280, BT1300, and BT1350 by flipping the specimens upside down (after the first measurement) (see Fig. S4(a-d) [28]), to check for the effect of prior measurement history, if any, on the shape of the bipolar *S-E* curves. We found no noticeable difference. In another experiment, we performed *S-E* measurements by reducing the diameter of the 0.15 mm BT1300 disc, and found that the large strain in the positive half-cycle gets dramatically reduced from 1.5% to 0.6% when the diameter was reduced from 10 mm to 4 mm (see Fig. S5(a and b) [28]). This reconfirms that the large strain in the positive half cycle is the apparent strain caused by the bending of the discs in the manner Fig 1b. In contrast, the strain of thin BT1280 disc is not dependent on the disc diameter size (see Fig. S5(c and d) [28]), suggesting that this strain is most likely the longitudinal strain of the piezoceramic.

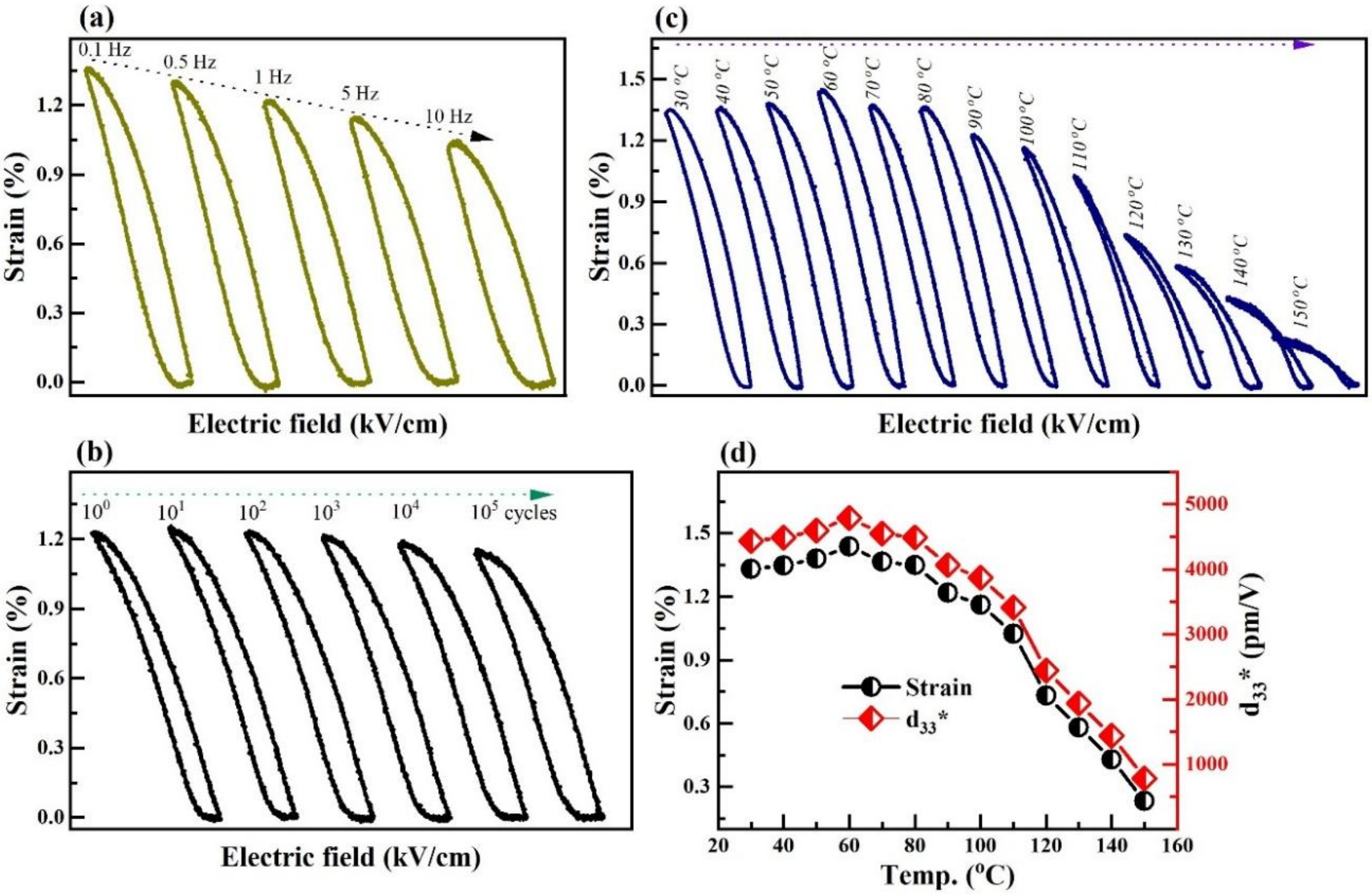

FIG. 2. Unipolar *S-E* curves of BT1280 ceramic measured at room temperature under a maximum field of -30 kV/cm (a) at different frequencies and (b) after $10^0$, $10^1$, $10^2$, $10^3$, $10^4$, and $10^5$ electric cycles at 1Hz. (c) Unipolar *S-E* curves of BT1280 measured under -30 kV/cm with 1Hz at different temperatures, and (c) longitudinal strain and $d_{33}$* value as a function of temperature. The arrow denoted the increase of frequency, cycle, and temperature direction.

We found the electrostrain to be frequency dependent (Fig. 2(a); the strain (at 30 kV/cm) decreases from ~1.3% to ~1.1% as frequency increased from 0.1 Hz to 10 Hz. We also evaluated the fatigue resistance of the thin BT1280 ceramic by recording the strain response up to $10^5$ cycles (Fig. 2(b)) and found a remarkable stability of the strain at ~1.2%. The robust fatigue resistance of BT1280 suggests its promise for practical actuator applications. We also examined the thermal stability of the large strain of thin BT1280 (Fig. 2(c) and 2(d)) and found it to be stable close to ~120 °C.

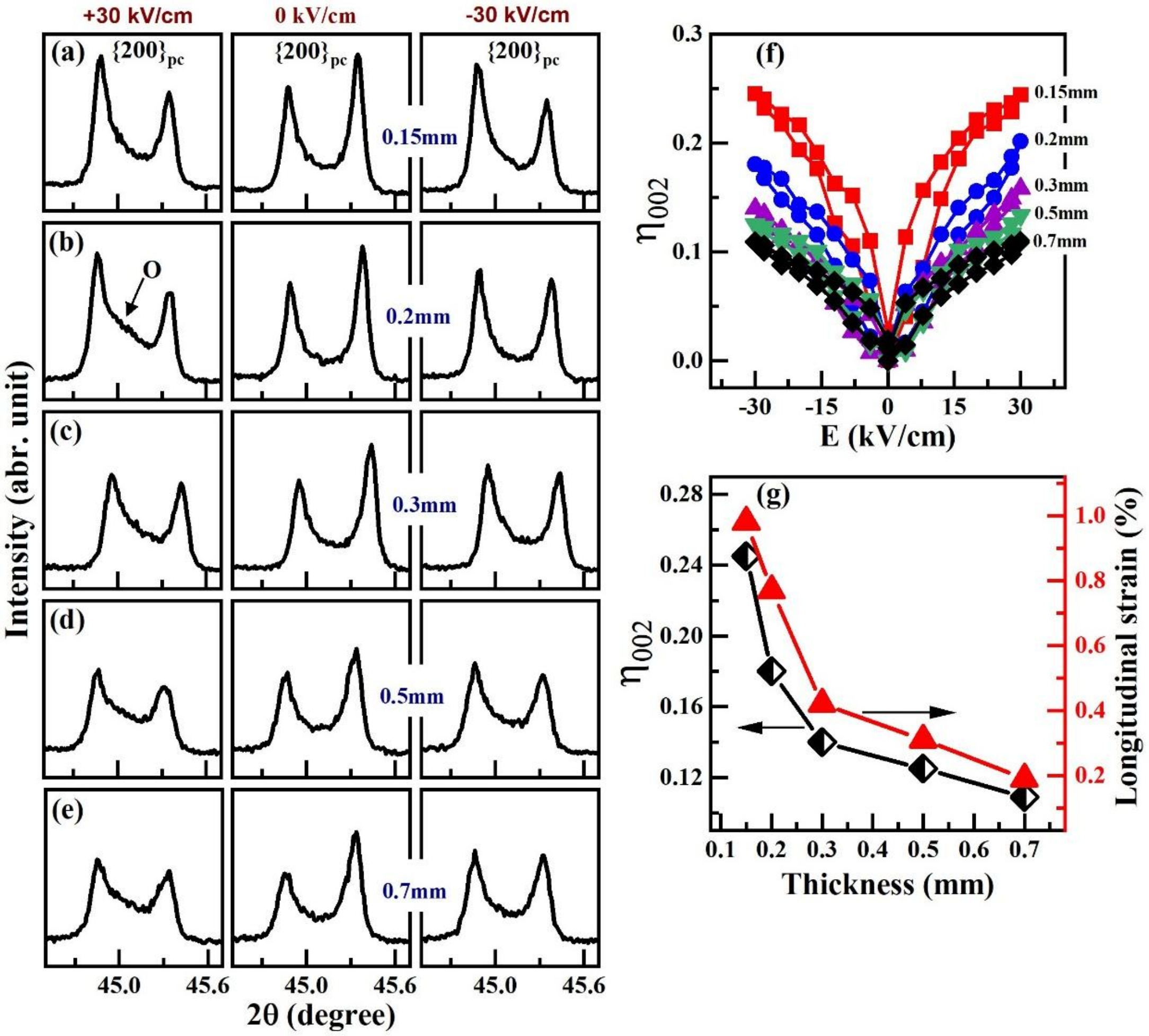

FIG. 3. Field dependence of the pseudocubic $\{200\}_{pc}$ Bragg profile of (a-e) 0.15 mm to 0.7 mm disc of BT1280 ceramic. The profiles shown are from the surfaces at positive(+ve) and negative(-ve) potential. This profile is doublet in the absence of field. The appearance of an additional peak on the application of field confirms field-driven tetragonal (T) to orthorhombic (O) transformation in the specimen. (f) The domain switching fraction ($\eta_{002}$) of different thickness discs of BT1280. (g) $\eta_{002}$ and longitudinal strain as a function of thickness for BT1280 ceramic at 30 kV/cm.

We performed x-ray (Cu-K$\alpha$1 radiation) diffraction in-situ with the field on BT1250, BT1280, BT1300, and BT1350 discs of different thicknesses ((Fig. 3(a-e) and see Supplemental Material [28], Fig. S6-S8)). The diffraction measurements were performed in reflection geometry with the field applied along the thickness axis. In this geometry, the diffraction data is from lattice planes which are normal to the field direction. Due to the frequent occurrence of dielectric breakdown during the XRD measurements with field on, we limited the maximum field to ±30 kV/cm. For consistency with the sign (positive/negative) of the field depicted in our bipolar *S-E* measurements (Fig. 1(d-g)), we referred to the field in the diffraction measurement as positive (negative) when the diffracting surface of the disc is at a positive (negative) potential. Starting with the virgin (specimen not subject to prior field), we performed measurements in two successive bipolar cycles. While the first cycle captures the irreversible changes in the domain configuration (and structural phase change, if any) vis-à-vis the virgin state, the second cycle (and onwards) captures the reversible field driven processes. We focused our attention on the two characteristic Bragg profiles namely the pseudocubic $\{111\}_{pc}$ and $\{200\}_{pc}$ to monitor the field driven structural/domain switching processes and concomitant lattice strain in the 111 plane. From the nature of the changes in the profile shape with field of the pseudo cubic $\{200\}_{pc}$ profile it is evident that, apart from switching of the ferroelastic domains (increase in the relative intensity of the tetragonal (002) peak with respect to the tetragonal (200) peak), electric field also causes a fraction of the tetragonal phase to change to orthorhombic phase (O). This is evident from the development of a small hump in between the (002) and (200) tetragonal peaks, labelled as O in Fig. 3(b), and see Supplemental Material in Fig. S6-S8(a) [28]. The intensity of the O peak is a bit higher in the 0.2 mm BT1280 (Fig. 3(b)) in comparison to 0.2 mm BT1300 (see Fig. S7(a) [28]) confirming enhanced propensity for electric field driven phase change in BT1280.

Our XRD measurements on BT1280 clearly reveal a consistent increase in the switching fraction of the tetragonal domains ($\eta_{002}$) (see methods for details of calculating domain switching fraction [28]) when the thickness is reduced from 0.7 mm down to 0.15 mm. At 30 kV/cm, the fraction of the switched tetragonal domains increased from $\eta_{002} = 0.1$ in 0.7 mm thick disc to $\eta_{002} = 0.25$ in 0.15 mm thick disc (Fig. 3(g)). Important to note that the $\eta_{002}$ follows the same thickness trend as the macroscopic electrostrain (Fig. 3(g)) confirming that the strain enhancement on thickness reduction is a consequence of increased ability of the grains in the thin piezoceramics to switch more domains. Another point worthy of highlighting is that while the switching fraction ($\eta_{002}$) varies symmetrically under bipolar field cycling in 0.2 mm BT1250 (see Fig. S6(c) [28]) and BT1280 (Fig. 3(f)), switching becomes asymmetric in the 0.2 mm BT1300 (Fig. 4(a)) and BT1350 (see Fig. S8(c) [28]), specimens sintered at relatively higher temperatures. In both cases, the domain switching is relatively more at the positive surface in comparison to the negative surface (Fig. 4(a) and see Supplemental Material [28], Fig. S8(c)). As is common to most tetragonal ferroelectric perovskites, the field driven $\{111\}_{pc}$ lattice strain follows the same thickness trend as the tetragonal domain switching fraction (Fig. 4(b)) [27].

Fig. 4(c-h) compares the O1s x-ray photoelectron spectroscopy (XPS) profile collected from unpoled, positive and negative surfaces of BT1280 and BT1300. The peak at 530 eV correspond to the oxygen at the lattice site. The additional peak at 532 eV in the O1s XPS spectrum is associated with oxygen vacancies in oxides [29]. This peak is visible in BT1300 (Fig. 4(c-e)) but not clearly in BT1280 (Fig. 4(f-h)) confirming that BT1300 has relatively more oxygen vacancies than in BT1280. What is most interesting is that the relative intensity of the peak associated with oxygen vacancy is increased at the negative surface (Fig. 4(c)) and suppressed at the positive surface (Fig. 4(e)) of BT1300. This correlates well with the fact that the positively charged oxygen vacancies can migrate short distances in perovskite oxides and tend to accumulate at the negative surface and move away from the positive surface [30]. Together with the fact that oxygen vacancies tend to pin ferroelastic domain walls in

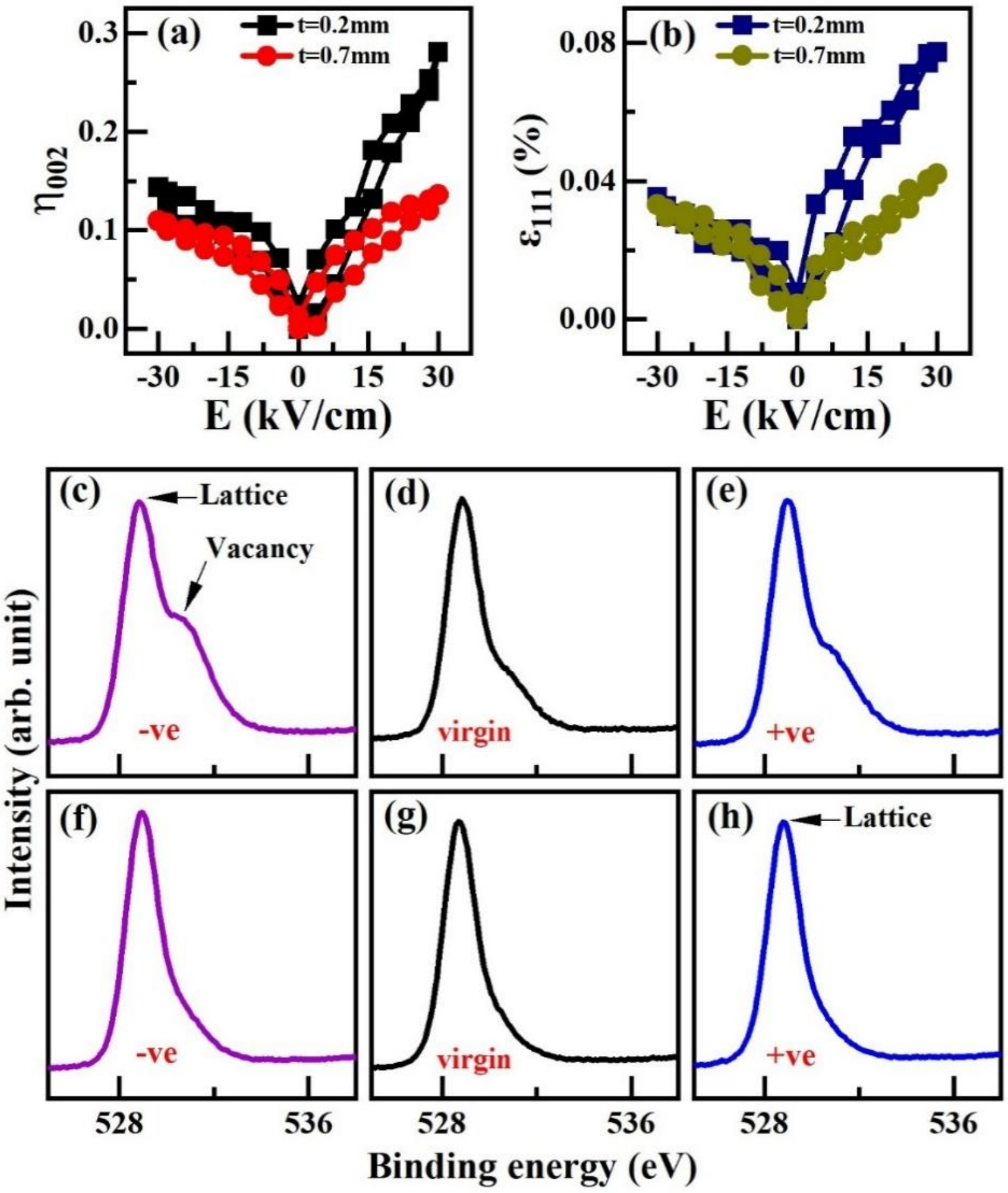

FIG. 4. (a) Domain switching fraction ($\eta_{002}$) and (b) lattice strain ($\varepsilon_{111}$) of thin and thick discs of BT1300. X-ray photoelectron spectra of O1s were collected on negative (purple), virgin (black) and positive (blue) surfaces of (c), (d), (e) BT1300, and (f), (g), (h) BT1280 ceramics.

ferroelectrics [31,32], their increased population near the grains at the negative surface will reduce $\eta_{002}$ in comparison to the grains near the positive surface, which is in conformity with our observations, Fig. 4(a). The relatively increased switching of domains at the positive surface in comparison to the negative surface (Fig. 4(a)) of 0.2 mm BT1300 will cause the piezoceramic layer near the positive electrode to exhibit more electrostrain (and a corresponding more lateral contraction) in comparison to the layer near the negative potential. We argue that this difference in the lateral contractions is the driving force which can induce the propensity for bending on application of field. Since the driving voltage is fed to the flat bottom electrode and the top electrode is maintained at ~ 0 V in our measurement setup, and the polarity dependent shape change appears as depicted in Fig. 1(a-c). This is in accordance with the display of large strain in the positive half cycle and relatively small in the negative half cycle of bipolar *S-E* measurements in bending discs (Fig. 1(f) and 1(g)).

Taking an unmodified $BaTiO_3$ as a model example, we confirm that large electrostrain in Pb-free polycrystalline piezoceramic is primarily driven by the reduction in the mutual intergranular clamping between the grains in a reduced thickness regime, and a resultant increase in the switching of the ferroelectric-ferroelastic domains. We also prove that defect dipoles play no role in strain enhancement, but oxygen vacancies can contribute to strain asymmetry during field reversal by causing the ferroelectric-ferroelastic domains at the positive and the negative surfaces to switch asymmetrically. We show that a thin $BaTiO_3$ piezoceramic with lesser oxygen vacancies can exhibit a robust fatigue resistance and thermally stable large longitudinal strain of 1.2 % making it suitable for a miniaturized high strain actuator application. We argue that this mechanism is likely operative in other Pb-free piezoceramics as well. The challenge, however, lies in the control of oxygen vacancies in different ferroelectric oxide systems. That a combination of thickness and oxygen vacancies can be used as a tuning parameter to control the electrodeformation behaviour of Pb-free polycrystalline piezoceramics offers the possibility of designing multi-axis force/torque sensors based on a thin monolithic Pb-free piezoceramics.

**Acknowledgments:** RR gratefully acknowledge John Daniels and Dragan Damjanovic for helpful discussion. RR acknowledges the Naval Research Board (Grant number NRB/4003/PG/MAT/561) for financial assistance.

**Data availability statement**: All relevant data are provided in this paper and the supplemental Material.

# <u>Supplemental Material</u>

## Experimental Procedure

Stoichiometric $BaTiO_3$ piezoceramic was prepared using the conventional solid-state reaction method. High-purity powders of $BaCO_3$ (99.8%, Alfa Aesar) and $TiO_2$ (99.8%, Alfa Aesar) were dried in a hot-air oven at 200 ℃ for 2 hours to remove the absorbed moisture. The powders were accurately weighed, mixed, and ball-milled in acetone media for 12 hours; the dried and milled powders were then calcined in a covered alumina crucible at 1100 ℃ for 6 hours in air. The calcined powders were reball milled for 12 hours. The reball-milled powders, mixed with 5% PVA, were pre-pressed into pellets with a thickness of 1.3 mm, then cold isostatically pressed at 300 MPa. All pellets were sintered at 1250 ℃,1280 ℃, 1300 ℃, and 1350 ℃ for 6 hours in air. The sintered pellets were polished to 0.7 mm - 0.15 mm and were electrode with silver paste on both sides. Then, the obtained pellets were annealed at 600 ℃ for an hour to remove residual strain and polymer substance, and well adhered to the specimen and electrode for the electrical test. The ferroelectric loops and strain curves were measured on silver pasted unpoled and unaged pellets at field of 3 kV/mm and room temperature with frequency of 1 Hz in silicone oil bath using a ferroelectric workstation (Radiant Technologies Inc., USA). The Radiant Precision Test System is equipped with a Fiber-optic MTI Fotonic sensor that measures the vertical displacement of the top electrode caused by the dimensional changes induced in the piezoelectric specimen kept beneath it. X-ray powder diffraction (XRPD) measurements were carried out on the unpoled powder in the $2\theta$ range of $15^o$ to $100^o$ at a scan rate of $1^o$/min with a step size of $0.01^o$ using a high-resolution laboratory x-ray diffractometer (Smartlab, Rigaku, Japan) operating at 4.5 kW power with a rotating copper anode enabled with a Germanium single crystal monochromator in the source arm. The density of the disk samples was measured by Archimedes principle liquid displacement method and all the specimens were found to be more than 95% dense. A scanning electron microscope (FESEM, Zeiss) was used to capture micrographs of the polished and thermally etched samples to study their morphology and grain-size distribution. Prior to the SEM imaging disk samples were gold sputtered for 6 minutes to avoid electron accumulation during imaging. The X-ray photoelectron spectroscopy (XPS) measurements were carried out using a Thermo K-Alpha spectrometer using Al K$\alpha$ as a monochromatic X-ray source (1486.6 eV). The base pressure of the analysis chamber was $1.5 \times 10^{-9}$ torr. The XPS spectra were recorded with pass energy of 200 eV and a resolution of 1 eV. All high-resolution scans were collected with an energy step size of 0.1 eV and a dwell time of 50 ms with a pass energy of 50 eV. The x-ray spot size on the sample was 400 micrometers. Data collection was accomplished using a computer-interfaced digital pulse counting system using the software “Thermo Avantage”. The sample was exposed to plasma etching (the etch rate of the Argon ion is 0.2 nm/sec at 1kV, which is optimized on the reference of $Ta_2O_5$) for 6 minutes in the analysis chamber at the argon pressure of about $5 \times 10^{-6}$ torr, 1kV accelerating voltage for argon ions and 330V focus voltages. The size of the etched area is 2mm. FG03 Argon ions are used as flood guns to compensate for the charge effects of the sample in the XPS setup. Spectra were calibrated using the adventitious carbon fixed at a binding energy (B.E.) of 284.8 eV.

In situ x-ray diffraction with field measurements were performed using a rotating anode Rigaku (Model: Smart Lab) diffractometer machine with Johanson monochromator in the incident beam to remove the Cu-K$\alpha_2$ radiation. Diffraction data was collected in the reflection geometry. Both surfaces of the circular piezoceramic discs were sputter-coated with gold for electrical contacts. Diffraction data as a function of field was collected for the characteristic pseudo cubic Bragg profiles $\{h00\}_{pc,}$ and $\{hhh\}_{pc}$ from one of the surfaces. We refer to the field as positive (negative) when the diffracting surface is in contact with the positive (negative) voltage. For each specimen, starting from the virgin disc, we collected diffraction data in two bipolar field cycles. The changes in the first cycle are associated with the poling of the virgin piezoceramic. The reversible processes are captured in the second bipolar cycle and onwards. Measurements were performed on different piezoceramics with thicknesses ranging from 0.7 to 0.15 mm. The thickness of a given disc was reduced manually by polishing both sides of the surface on emery paper. Before the measurements (in situ x-ray diffraction, etc.), the polished discs were thermally annealed to remove the residual stress induced by the surface grinding. Estimation of domain switching fraction and lattice strain, the switching of the ferroelectric-ferroelastic domains on application of electric field leads to a relative change in the intensity of the symmetry related Bragg peaks in the x-ray diffraction pattern. For perovskite based piezoelectrics, such as BT is a tetragonal (T) ferroelectric phase. For the tetragonal phase, the change in the relative intensity of the $(002)_T$ and $(200)_T$ Bragg peaks gives information about the extent of switching of the tetragonal domains via the relation [6].

$$\eta_{002,T} = \frac{\frac{I_{002}}{I'_{002}}}{\frac{I_{002}}{I'_{002}} + 2\frac{I_{200}}{I'_{200}}} - \frac{1}{3}$$

The primed and the unprimed quantities are intensity of the corresponding Bragg peak before and after the application of electric field.

The lattice strain along the non-polar direction in the tetragonal phase was determined using the shift in the peak position of $(111)_T$ peak with electric field using the expression [6].

$$\varepsilon_{111} = \frac{d_{111}(E) - d_{111}(0)}{d_{111}(0)}$$

where $d_{111}(E)$ and $d_{111}(0)$ represent the d-spacing of (111) plane with and without the application of electric field, respectively.

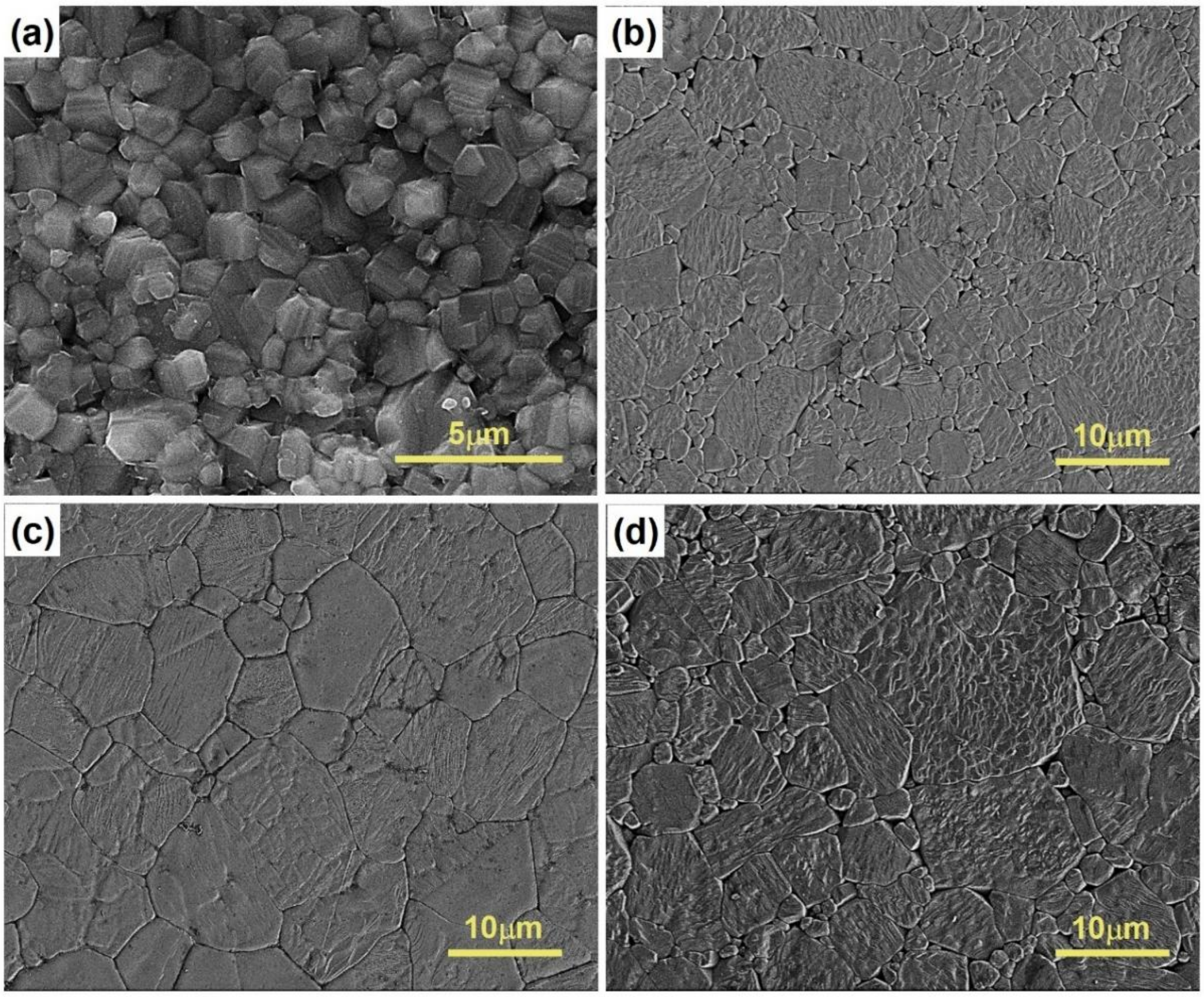

FIG. S1. Scanning electron micrographs of BT ceramic sintered at (a) 1250 ℃, (b) 1280 ℃, (c) 1300 ℃ and (d) 1350 ℃. All specimens exhibit a dense microstructure, with average grain sizes of 0.84 μm, 12 μm, 22 μm, and 27 μm for BT1250, BT1280, BT1300, and BT1350, respectively.

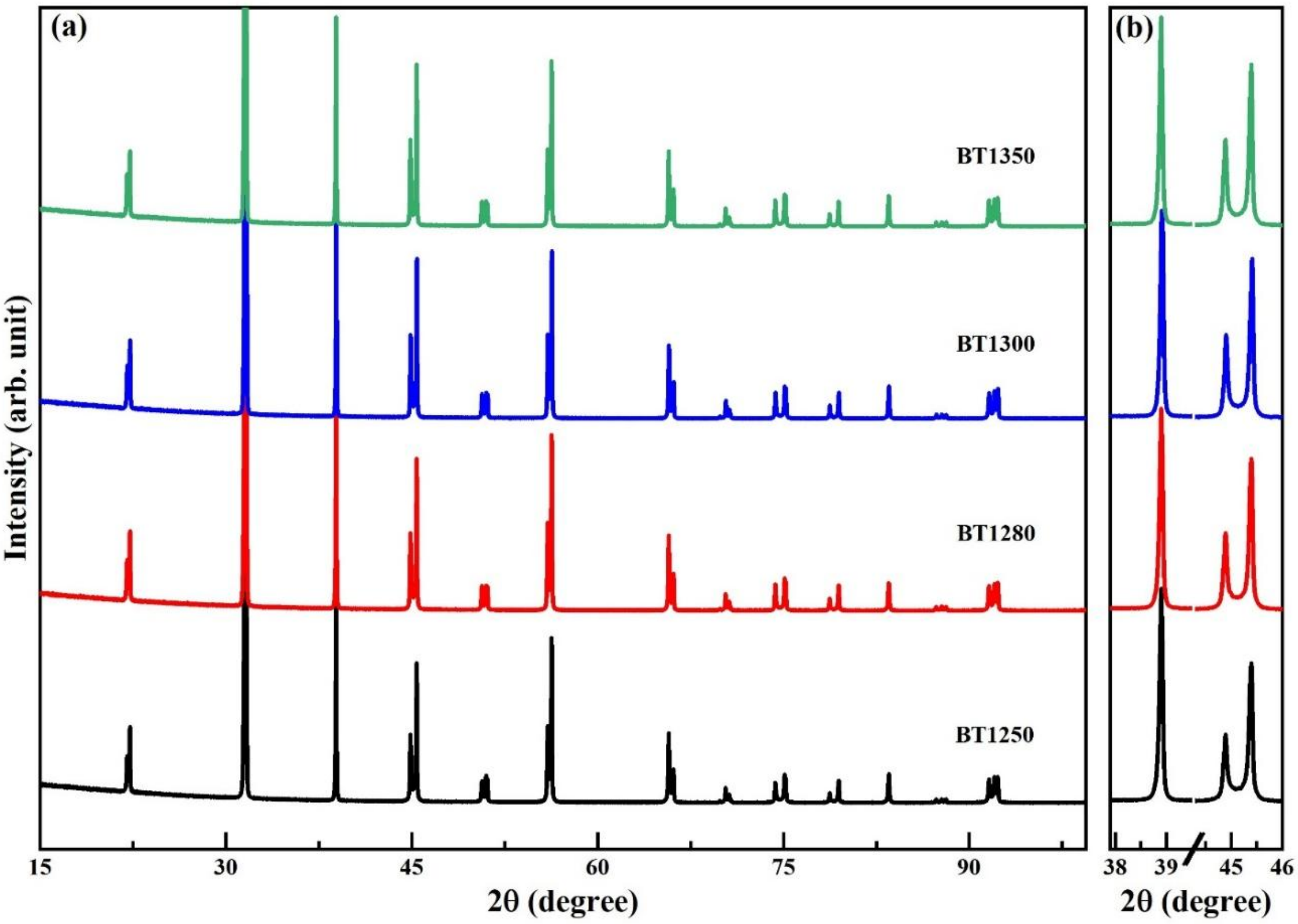

FIG. S2. X-ray powder diffraction profiles of unpoled BT1250, BT1280, BT1300 and BT1350 ceramics with $2\theta$ (a) from 15 to $100^{o}$ and (b) from 38 to $46^{o}$.

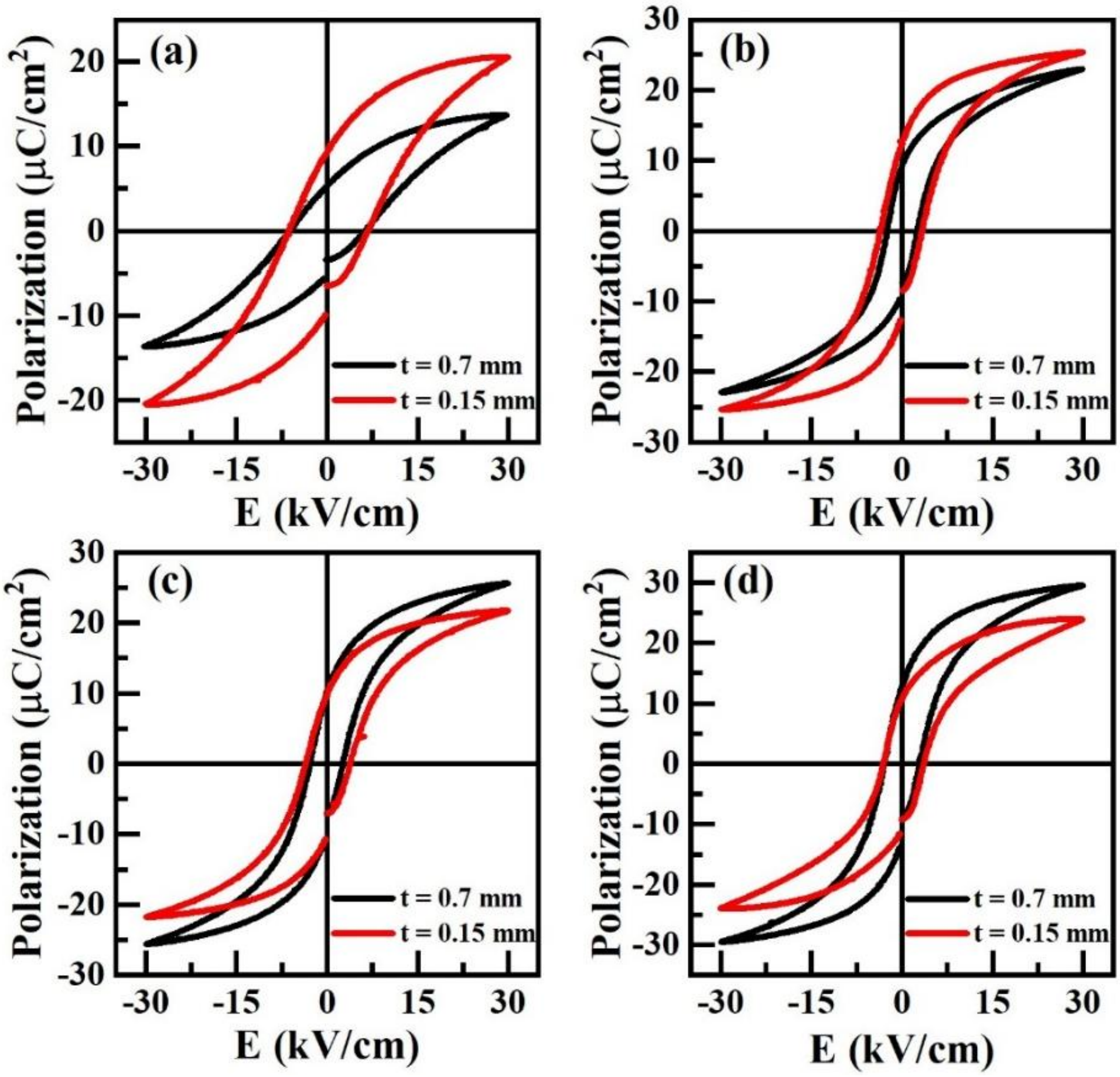

FIG. S3. Ferroelectric (*P-E*) loops of thick (0.7mm) and thin(0.15mm) (a) BT1250, (b) BT1280, (c) BT1300, and (d) BT1350 ceramics.

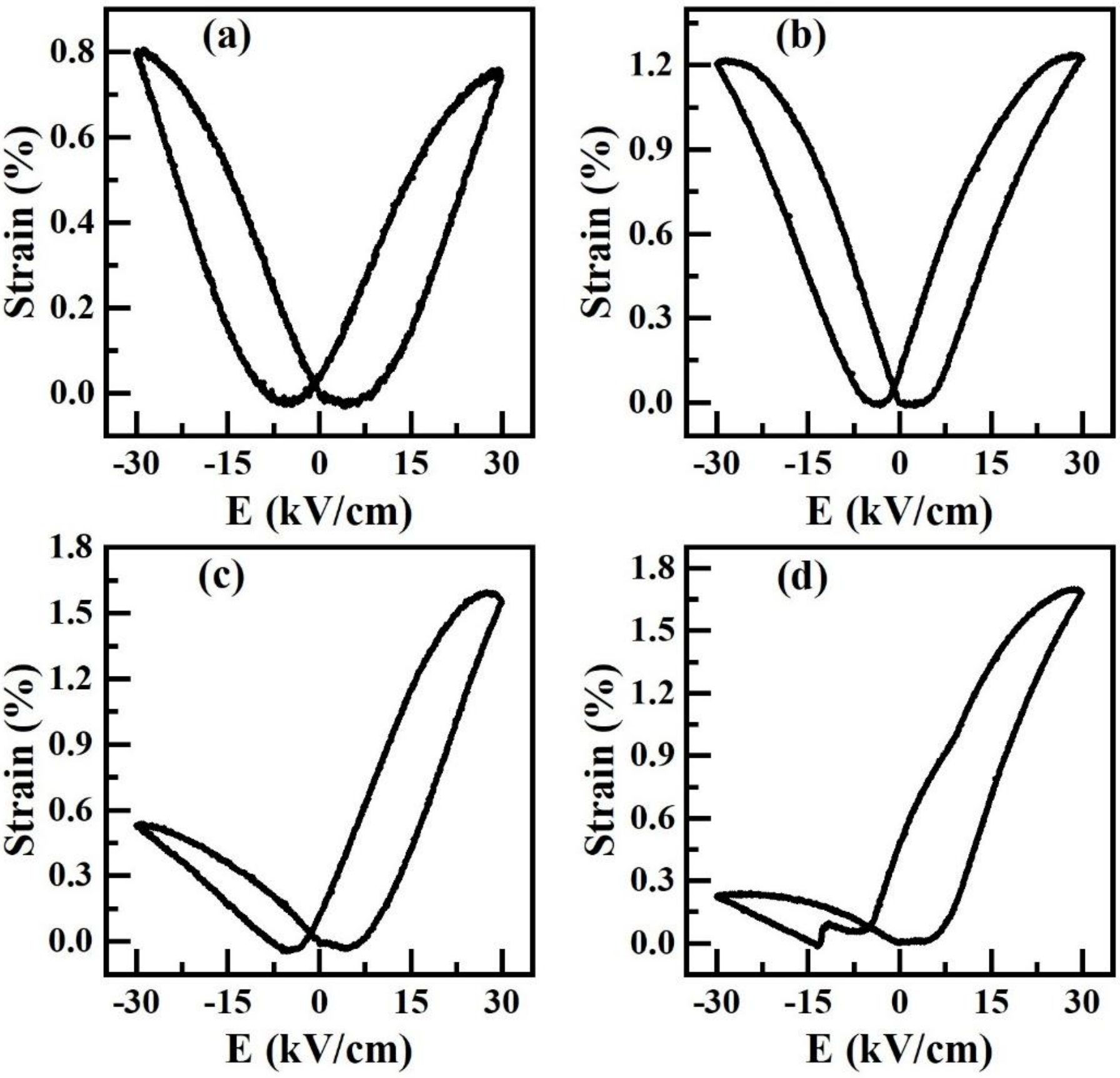

FIG. S4. Bipolar strain-field (*S-E*) curves were measured on the specimen flipped upside down 0.15 mm discs of (a) BT1250, (b) BT1280, (c) BT1300, and (d) BT1350 under a maximum field of 30 kV/cm with 1Hz at room temperature.

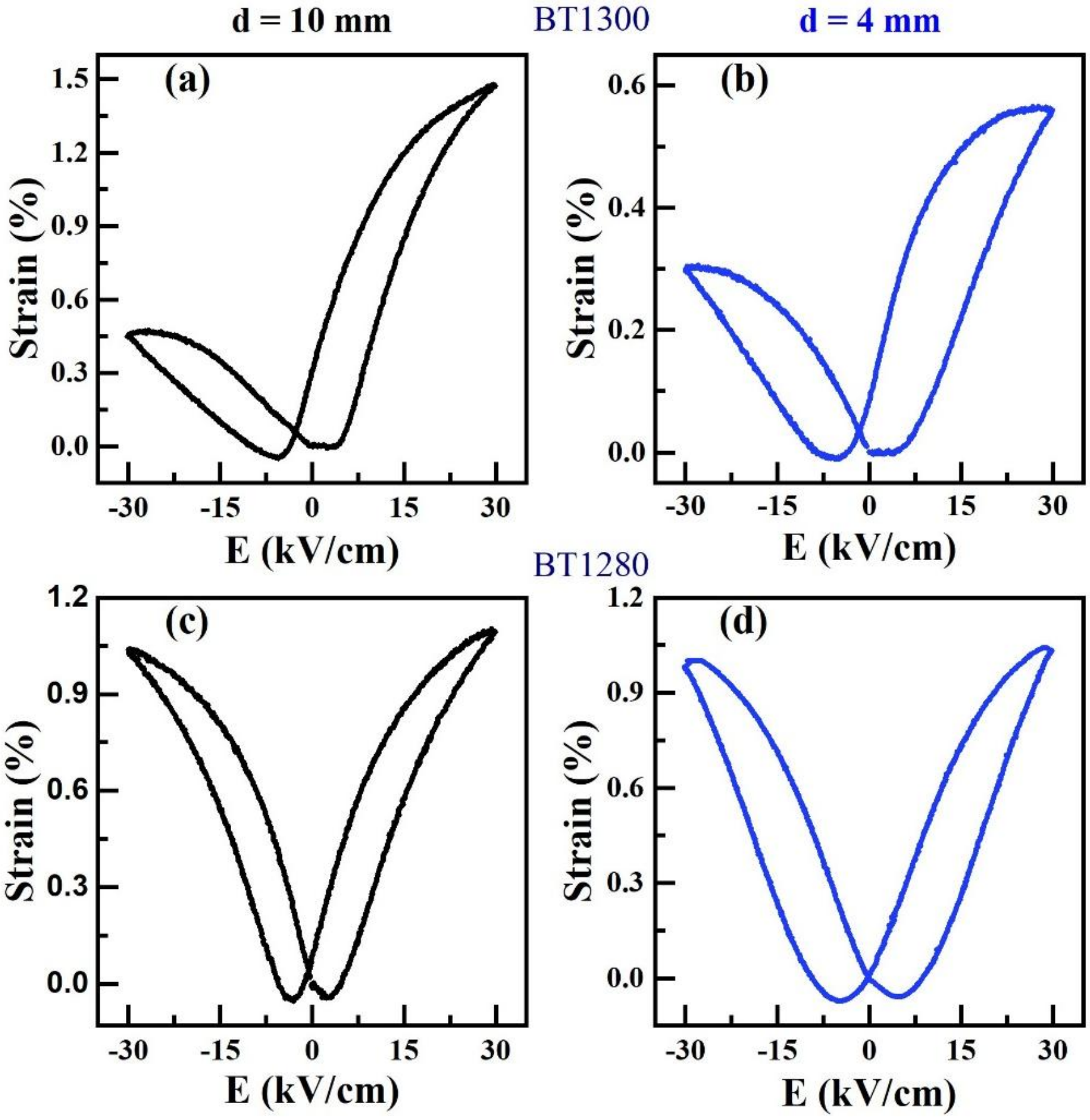

FIG. S5. Bipolar strain of 0.15 mm of BT1300 ceramic with disc diameter (a) 10 mm and (b) 4 mm, and the 0.15 mm BT1280 ceramic with disc diameter of (c) 10 mm and (d) 4 mm. The positive and negative half cycles of diameter-dependent bipolar strain measurement for thin BT1280 showed insignificant differences, whereas the positive half cycle of thin BT1300 ceramic decreased by 60% as the diameter of the disc decreased from 10 mm to 4 mm. The diameter-dependent bipolar strain measurement confirmed the induced bending deformation under an electric field in thin BT1300 ceramic.

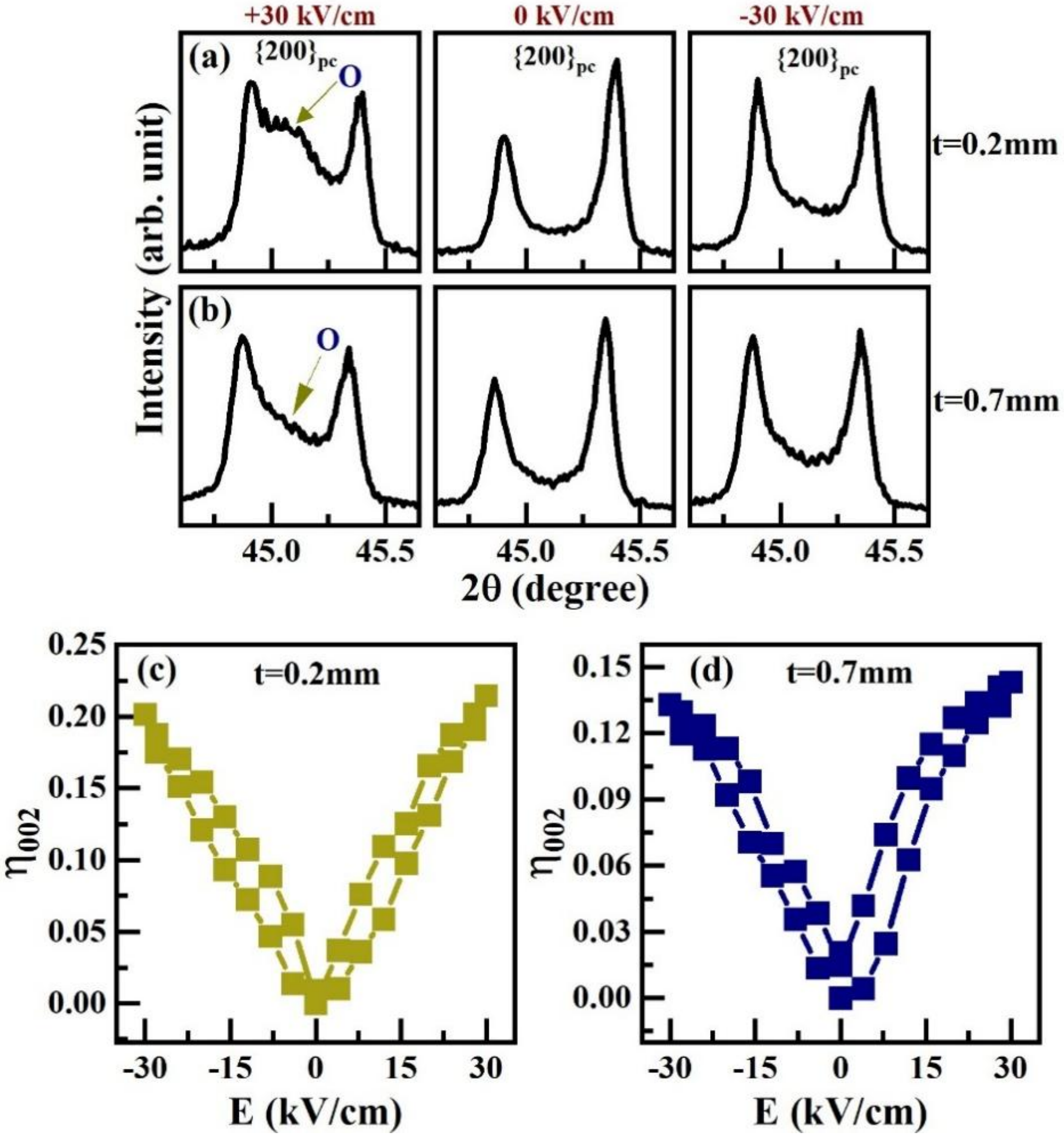

FIG. S6. Field dependence of the pseudocubic $\{200\}_{pc}$ Bragg profile of (a) thin (0.2mm) and (b) thick (0.7mm) disc of BT1250 ceramic. The profiles are shown from the surfaces at positive (+ve) and negative (-ve) potential. This profile is doublet in the absence of field. The appearance of an additional peak on the application of field confirms field-driven tetragonal (T) to orthorhombic (O) transformation in the specimen. The domain switching fraction ($\eta_{002}$) of (c) 0.2 mm and (d) 0.7 mm of the BT1250 specimen.

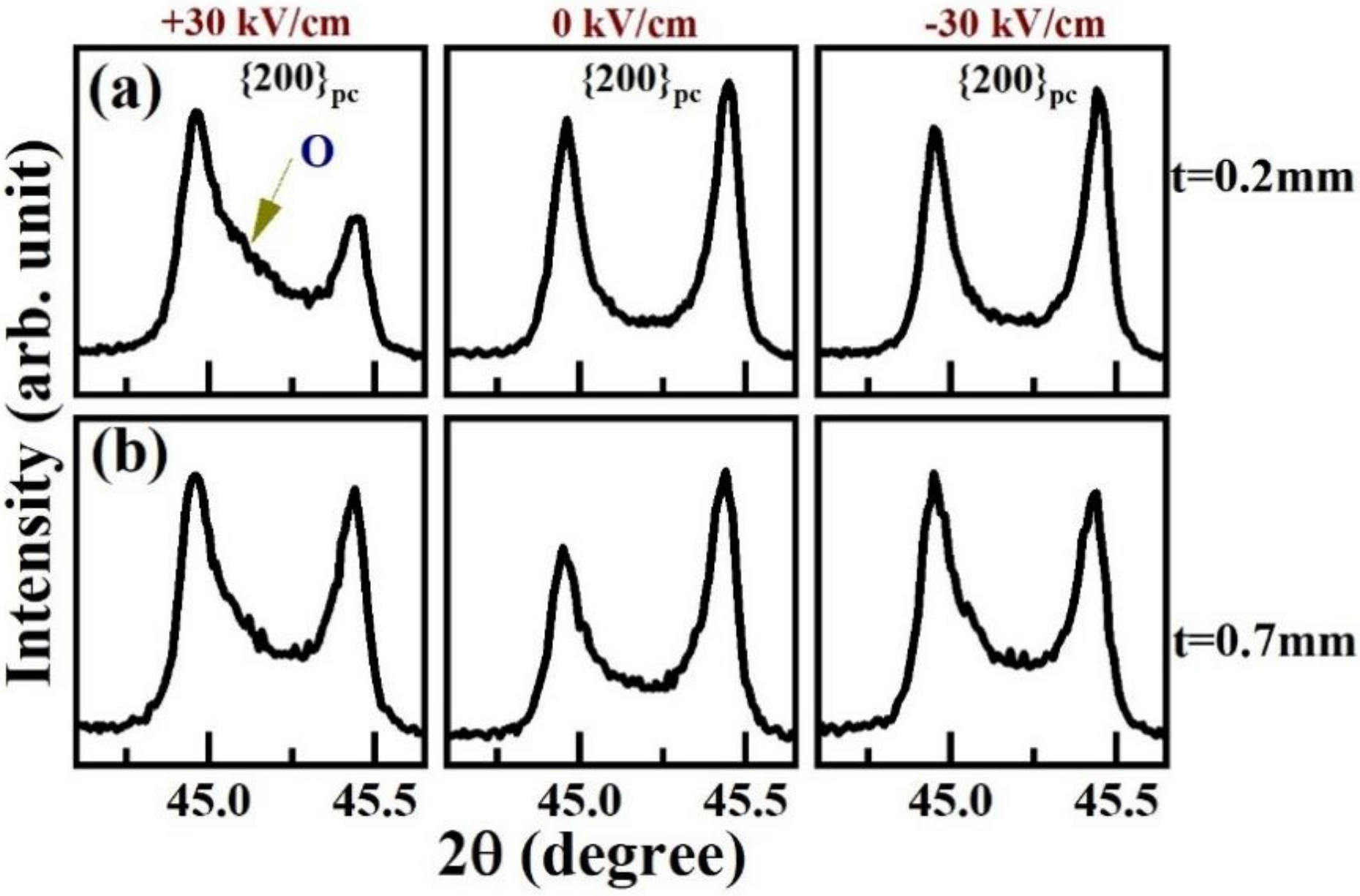

FIG. S7. Field dependence of the pseudocubic $\{200\}_{pc}$ Bragg profile of (a) thin (0.2 mm) and (b) thick (0.7 mm) disc of BT1300 ceramic. The profiles are shown from the surfaces at positive (+ve) and negative (-ve) potential.

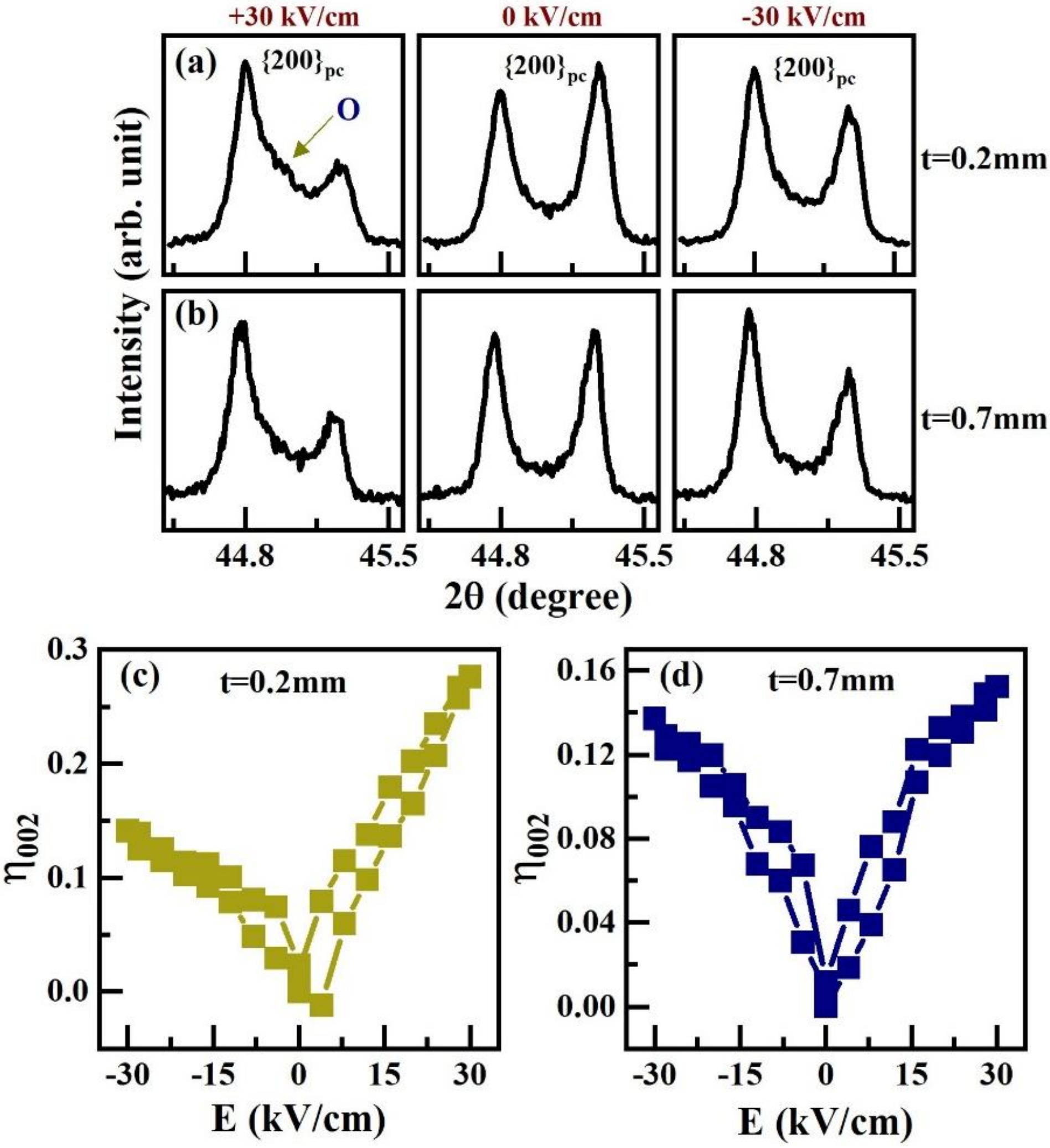

FIG. S8. Field dependence of the pseudocubic $\{200\}_{pc}$ Bragg profile of (a) thin (0.2 mm) and (b) thick (0.7 mm) disc of BT1350 ceramic. The profiles are shown from the surfaces at positive (+ve) and negative (-ve) potential. The domain switching fraction ($\eta_{002}$) of (c) 0.2 mm and (d) 0.7 mm of the BT1350 specimen.